# LiPNOF: A Predicted Mixed-Anion Deep-Ultraviolet Nonlinear Optical Material

Polina Yu. Cherezova*, Dmitry V. Rybkovskiy, Artem R. Oganov

Skolkovo Institute of Science and Technology, Bolshoy Boulevard 30, bld. 1, 121205 Moscow, Russia

*Email: pol.cherezz@gmail.com

## ABSTRACT

We combine evolutionary crystal structure prediction with first-principles calculations to determine the ground-state structure of the equiatomic Li–P–N–O–F composition and identify LiPNOF, a mixed-anion compound that is predicted to be dynamically and thermodynamically stable and to exhibit promising NLO properties. LiPNOF crystallizes in the noncentrosymmetric monoclinic space group *C*c (No. 9) and forms a three-dimensional framework of $PN_2OF$ and $LiO_2FN$ tetrahedra that share anions and alternate throughout the structure. HSE06 calculations yield an indirect band gap of 7.0 eV and a nearly equal direct gap, corresponding to a band-gap-derived cutoff wavelength of approximately 177 nm. The largest second-harmonic generation coefficient, $|d_{33}| = 1.61–1.66$ pm $V^{-1}$, is about three times the value obtained for KDP within the same computational scheme, and the maximum birefringence reaches $\Delta n = 0.105$ at 1064 nm. The calculated refractive-index dispersion further indicates that phase matching is possible at a fundamental wavelength of 378.9 nm, corresponding to second-harmonic generation at 189.5 nm in the DUV region. Relative to a broad NLO dataset, LiPNOF lies on the three-dimensional Pareto front of cutoff edge, birefringence, and SHG coefficient — three mutually competing figures of merit, so that no compound in the dataset is simultaneously better in all of them, and data-driven models predict it to be synthesizable. These results indicate that phosphorus-centered P–N–O–F units may serve as building blocks for Be-free non-π-conjugated DUV NLO materials.

## I. INTRODUCTION

Nonlinear optical (NLO) crystals capable of operating in the deep-ultraviolet (DUV) region are essential for modern photonics, laser technology, and high-resolution spectroscopy. Second-harmonic generation (SHG), which converts incident light into radiation with doubled frequency, provides an efficient route to coherent short-wavelength laser sources for laser processing, semiconductor photolithography, precision spectroscopy, and photoemission experiments [1,2]. The development of practical DUV NLO crystals nevertheless remains challenging, because several demanding properties must be achieved simultaneously.

An efficient DUV NLO material should combine a wide band gap, a strong second-order nonlinear response, and sufficient birefringence. A wide band gap is required to ensure transparency in the DUV spectral range, large SHG coefficients are necessary for efficient frequency conversion, and sufficient birefringence is needed to compensate for the refractive-index dispersion between the fundamental and second-harmonic waves. As commonly adopted preliminary criteria, the band gap should exceed approximately 6.2–6.3 eV, corresponding to an absorption edge below 200 nm, while the SHG coefficient should be at least comparable to that of $KH_2PO_4$ (KDP; $d_{36}$ = 0.39 pm/V) [2,3]. A birefringence of approximately 0.05–0.10 is generally considered a suitable range for DUV NLO crystals [4]. These requirements are difficult to balance within a single compound: according to Miller's rule and related empirical trends [5], a stronger nonlinear susceptibility is often associated with a smaller band gap, which is unfavorable for DUV transparency. This intrinsic trade-off between optical nonlinearity and transparency is one of the central obstacles in the search for new DUV NLO materials.

Several benchmark DUV NLO crystals, including $KH_2PO_4$ (KDP), $\beta$-$BaB_2O_4$ (BBO), and $KBe_2BO_3F_2$ (KBBF), have played an important role in nonlinear frequency conversion, yet each of them has limitations. KDP exhibits excellent UV transparency, but its relatively weak SHG response and limited birefringence restrict its applicability for short-wavelength frequency conversion [2]. BBO is one of the most widely used UV NLO crystals and exhibits large optical anisotropy; however, its shortest accessible second-harmonic wavelength is approximately 205 nm, which limits its application for direct frequency doubling in the DUV region [6,7]. KBBF remains a key DUV NLO crystal capable of direct SHG in the deep-ultraviolet range, but its practical application is limited by the presence of toxic Be and by the difficulty of growing large high-quality crystals, which follows from its layered growth habit [8]. The discovery of new Be-free DUV NLO materials with a better balance of transparency, birefringence, and SHG response therefore remains highly desirable.

The search for DUV NLO crystals has traditionally been dominated by $\pi$-conjugated systems such as borates, carbonates, and nitrates, in which planar anionic groups including $[BO_3]^{3-}$, $[CO_3]^{2-}$, and $[NO_3]^{-}$ provide large microscopic hyperpolarizability and optical anisotropy [4,9,10]. The stringent requirements for DUV frequency conversion have, however, stimulated the exploration of alternative chemical spaces beyond conventional $\pi$-conjugated frameworks. Non-$\pi$-conjugated systems, including phosphates, sulfates, sulfamates, fluorophosphates, and mixed-anion oxyfluoride compounds, have emerged as promising candidates in this context [11–13].

Phosphate-based compounds are especially attractive because strongly bonded $[PO_4]$ tetrahedra usually give rise to wide band gaps and short UV absorption edges [14,15]. However, the high local symmetry and weak polarizability anisotropy of regular $[PO_4]$ tetrahedra often result in modest SHG responses and insufficient birefringence in simple phosphates. A common strategy to overcome this limitation is to dissimilate the tetrahedral oxyanions by partial anion substitution [16]. In this regard, fluorination can generate asymmetric oxyfluoride units such as $[PO_3F]^{2-}$ and $[PO_2F_2]^{-}$, which have been shown to improve the balance among UV transparency, birefringence, and nonlinear optical response [16,17]. Nitrogen incorporation into P–O frameworks provides another way to modify the local bonding environment and to construct polar non-$\pi$-conjugated units with enhanced optical anisotropy [18].

Several related phosphorus-centered mixed-anion systems support this design concept. Phosphorus oxynitride motifs, such as the polar $[PN_2O_2]$ tetrahedra in predicted PNO [18] and the $[PO_3NH_3]^{-}$ units in $NaPO_3NH_3$ [19], have been proposed as effective non-$\pi$-conjugated building units for DUV NLO materials. P–N–F chemistry, represented for example by poly(difluorophosphazene), $PNF_2$, further suggests that P–N and P–F bonding can coexist in wide-gap optically relevant frameworks [20]. These examples indicate that P–O–F, P–N–O, and P–N–F units have each been explored as useful components for optical functional materials, whereas their integration within crystalline P–N–O–F frameworks remains much less developed.

The chemical accessibility of the relevant Li–P–O–F and Li–P–O–N subsystems is further supported by known lithium phosphorus mixed-anion compounds. $LiPO_2F_2$ is a known lithium difluorophosphate and demonstrates the ability of Li-containing compounds to stabilize P–O–F frameworks [21], while LiPON materials represent a well-established Li–P–O–N family widely studied as solid electrolytes [22,23]. More directly, nitrogen and fluorine have been incorporated together into a single lithium phosphate network in oxyfluoronitride phosphate glasses, in which fluorine is bonded to the phosphate network as local $PO_2FN$ units rather than being confined to a residual LiF phase [24]. Although these compounds are not DUV NLO crystals, they show that lithium phosphorus oxyfluoride and oxynitride chemistries are experimentally accessible. Crystalline Li–P–N–O–F compounds can therefore be regarded as a reasonable but largely unexplored extension of phosphate-based mixed-anion chemistry toward DUV NLO materials.

Motivated by these observations, we examine LiPNOF, a new mixed-anion compound selected on the basis of valence considerations within the Li–P–N–O–F chemical space. In this system, Li is introduced mainly as a charge-balancing and framework-stabilizing cation, whereas the optical functionality is expected to originate primarily from the phosphorus-centered mixed-anion framework. Crystal structure prediction followed by first-principles calculations reveals a noncentrosymmetric LiPNOF phase with promising DUV NLO characteristics, indicating the potential of Li–P–N–O–F mixed-anion chemistry for the design of Be-free non-π-conjugated optical materials.

## II. COMPUTATIONAL METHODS

Crystal structure prediction for LiPNOF was performed using the evolutionary algorithm implemented in USPEX [25–27]. MatterSim [28] was employed for structural relaxation and energy evaluation during the evolutionary searches. The Li:P:N:O:F atomic ratio was fixed at 1:1:1:1:1 on the basis of charge-balance considerations. Independent searches were carried out for cells containing from one to ten formula units, corresponding to 5–50 atoms per cell.

The initial population comprised 60 structures; each subsequent generation contained 40 structures produced by heredity, symmetric random generation, softmutation, and atomic permutation in a ratio of 2:2:1:1. Each search was terminated after 50 generations. The structures obtained from all searches were subsequently reoptimized within density functional theory using the Vienna Ab initio Simulation Package (VASP) [29,30] and the Perdew–Burke–Ernzerhof (PBE) exchange-correlation functional [31]. The lowest-energy LiPNOF polymorphs were retained for further analysis.

The thermodynamic stability of the predicted structures was assessed by constructing the convex hull of the Li–P–N–O–F chemical space. Reference phases containing Li, P, N, O, F, or their subcombinations were retrieved from the Materials Project database [32]. The reference set included all experimentally reported compounds together with computationally predicted phases having an energy above the hull not exceeding 0.01 eV $atom^{-1}$. To ensure a consistent comparison of total energies, all reference phases and predicted LiPNOF structures were fully relaxed at the PBE level using a plane-wave cutoff energy of 600 eV and the same computational settings. The *Cc* polymorph of LiPNOF, which lies on the convex hull, was selected for subsequent structural, phonon, electronic, and optical characterization.

The final geometry optimization of the selected *Cc*-LiPNOF structure was performed in VASP using the PBE functional. The plane-wave cutoff and k-point mesh were considered converged when further refinement changed the optimized lattice-vector lengths by less than 0.01 Å. On the basis of these tests, a plane-wave kinetic-energy cutoff of 900 eV and a $2 \times 2 \times 2$ Monkhorst–Pack [33] k-point mesh were employed. The standard PAW–PBE datasets supplied with VASP were used [34,35], namely the Li_sv, P, N, O, and F potentials, corresponding to the valence-electron configurations Li $1s^2\ 2s^1$, P $3s^2\ 3p^3$, N $2s^2\ 2p^3$, O $2s^2\ 2p^4$, and F $2s^2\ 2p^5$.

The electronic band structure and band gap of LiPNOF were calculated using the screened hybrid Heyd–Scuseria–Ernzerhof (HSE06) functional [36–38] as implemented in VASP. On the basis of convergence tests, the plane-wave kinetic-energy cutoff was set to 600 eV and the Brillouin zone was sampled using a $4 \times 4 \times 4$ Monkhorst–Pack k-point mesh. The HSE06 calculations employed the GW-compatible PAW–PBE datasets Li_sv_GW, P_GW, N_GW, O_GW, and F_GW supplied with VASP, corresponding to the valence-electron configurations Li $1s^2\ 2s^1$, P $3s^2\ 3p^3$, N $2s^2\ 2p^3$, O $2s^2\ 2p^4$, and F $2s^2\ 2p^5$. The high-symmetry k-point path used for the band-structure calculation was generated with the HighSymmKpath implementation in the pymatgen library [39,40]. The projected density of states was also calculated at the HSE06 level using the same PAW datasets, plane-wave cutoff, and k-point sampling as those employed for the band-gap calculation.

The second-order nonlinear optical response of LiPNOF was calculated using the ABINIT package [41,42] within two complementary theoretical approaches. The static second-harmonic generation (SHG) coefficients were evaluated using density-functional perturbation theory (DFPT) [43] within the perturbation-expansion-after-discretization (PEAD) formalism [44], whereas the frequency-dependent SHG susceptibility was obtained within the independent-particle approximation (IPA) [45]. The ABINIT calculations employed the Perdew–Wang LDA functional [46] and scalar-relativistic optimized norm-conserving Vanderbilt pseudopotentials generated with ONCVPSP 3.3.0 [47] and distributed as part of the standard PseudoDojo NC-SR v0.4 PW-LDA set [48], corresponding to the valence-electron configurations Li $1s^22s^1$, P $3s^23p^3$, N $2s^22p^3$, O $2s^22p^4$, and F $2s^22p^5$.

The SHG coefficients were obtained from the calculated second-order susceptibility according to the conventional relation $d_{\mathrm{ijk}} = \chi^{(2)}{}_{\mathrm{ijk}}/2$ [44]. Convergence with respect to the plane-wave cutoff, k-point sampling, and number of bands was considered achieved when the maximum change in the SHG coefficients fell below 0.01 pm $V^{-1}$. The IPA calculations employed a 35 Ha cutoff, a $4 \times 4 \times 4$ k-point mesh, and twelve times more bands than occupied states, whereas the PEAD calculations used a 30 Ha cutoff and an $8 \times 8 \times 10$ k-point mesh. A scissor correction equal to the difference between the HSE06 and LDA band gaps was applied in the IPA calculations.

The birefringence of LiPNOF was calculated at the HSE06 level using VASP. The plane-wave cutoff, k-point mesh, and number of bands were considered converged when further refinement changed the calculated birefringence by less than 0.01. On the basis of these tests, a plane-wave cutoff of 600 eV and a $3 \times 3 \times 6$ k-point mesh were employed. The total number of electronic bands was set to seven times the number of occupied bands.

The dynamical stability of LiPNOF was examined using DFPT [43] as implemented in Quantum ESPRESSO [49,50]. The calculations were performed using the PBE functional and scalar-relativistic optimized norm-conserving Vanderbilt pseudopotentials generated with ONCVPSP 3.3.0 [47] and distributed as part of the PseudoDojo NC-SR v0.4 PBE library [48]. The Li $1s^22s^1$,

P $3s^23p^3$, N $2s^22p^3$, O $2s^22p^4$, and F $2s^22p^5$ states were included in the valence space. The geometry was re-optimized. Convergence tests yielded a wavefunction kinetic-energy cutoff of 100 Ry and a $3 \times 3 \times 3$ k-point mesh. Dynamical matrices were calculated on a $10 \times 10 \times 10$ q-point mesh selected on the basis of a separate convergence test.

The synthesizability of LiPNOF was evaluated using data-driven models trained on experimentally reported inorganic compounds. A composition-based synthesizability model (Synthesizability-stoi-CGNF [51]) was applied to the LiPNOF stoichiometry; the reported synthesizability score is the mean value over an ensemble of 100 independently trained models. Candidate precursor combinations were then generated with the SynthesisSimilarity model [52], which ranks precursor sets by their similarity to synthesis reactions reported in the literature. The suggested routes were subsequently screened thermodynamically: for each candidate reaction, the reaction energy was obtained from the DFT total energies of the reactants and of LiPNOF, computed at the PBE level with the same settings and reference phases used for the convex-hull construction, and only exothermic routes were retained for further analysis.

# III. RESULTS AND DISCUSSION

## A. Structure and stability

Crystal structures of LiPNOF were explored using the evolutionary algorithm implemented in USPEX. The global optimization identified the ground-state structure of the LiPNOF composition, which is described below.

The optimized structure of LiPNOF crystallizes in the noncentrosymmetric monoclinic space group *Cc* (No. 9) [53]. The lattice parameters are $a = 9.30$ Å, $b = 6.00$ Å, $c = 4.89$ Å, $\alpha = 90.00°$, $\beta = 91.05°$, and $\gamma = 90.00°$. The absence of inversion symmetry in this structure satisfies the symmetry requirement for the second-order nonlinear optical response. The CIF and POSCAR files of the optimized LiPNOF structure are provided in the Supplemental Material [54].

As shown in Figure 1, LiPNOF adopts a three-dimensional mixed-anion tetrahedral framework. The P atoms are coordinated in $PN_2OF$ tetrahedra and the Li atoms in $LiO_2FN$ tetrahedra. The two types of tetrahedra share anions and alternate throughout the structure, forming the three-dimensional framework. Each P-centered tetrahedron therefore contains N, O, and F simultaneously.

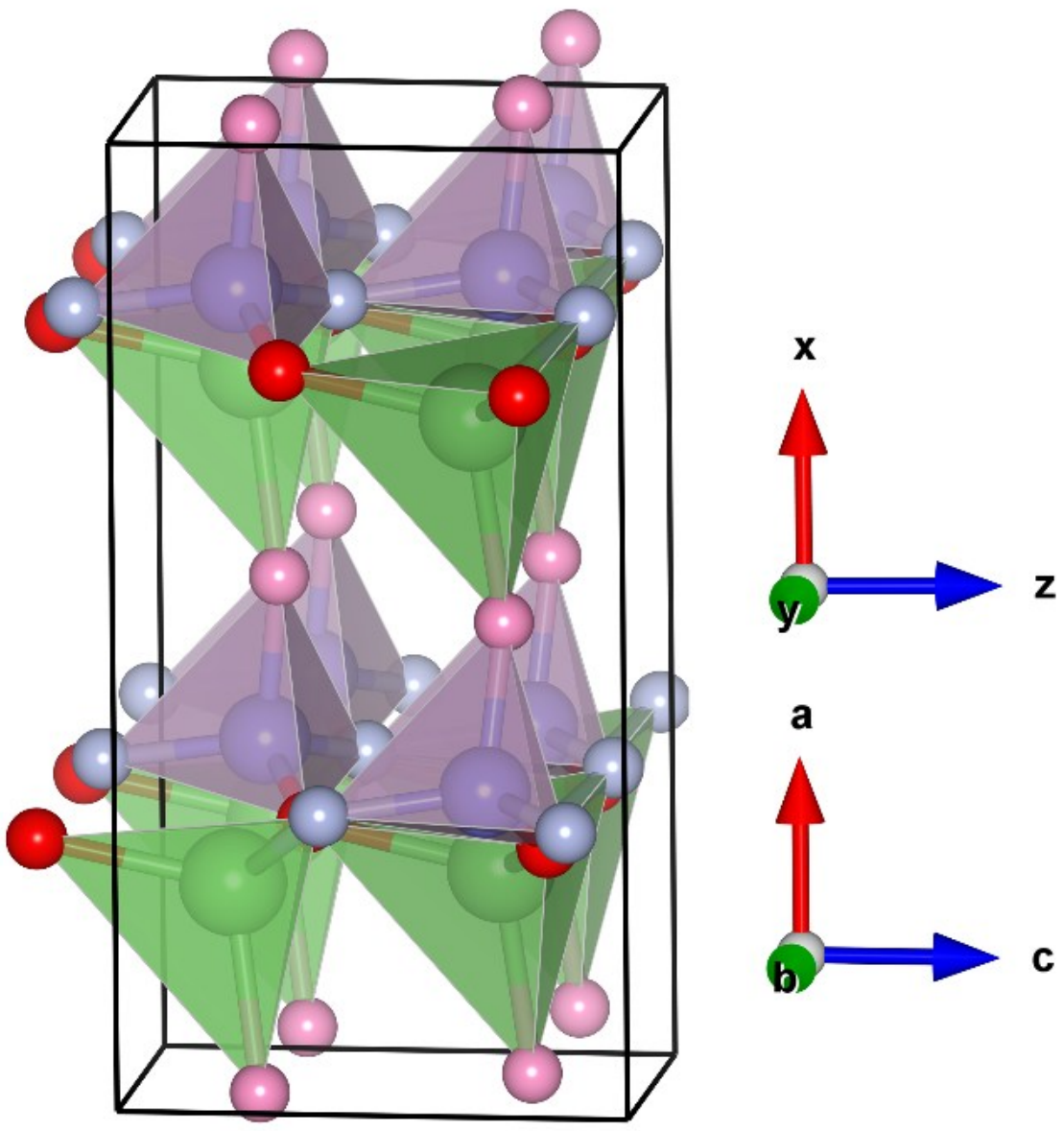

**Figure 1.** Crystal structure of the predicted monoclinic *Cc*-LiPNOF phase shown in polyhedral representation. The conventional unit cell is delineated by black solid lines. The arrows on the right indicate the orientation of the Cartesian axes $x$, $y$, and $z$ and the directions of the crystallographic basis vectors $a$, $b$, and $c$. Li, P, N, O, and F atoms are represented by green, purple, light-blue, red, and pink spheres, respectively.

The first Brillouin zone of LiPNOF, constructed using pymatgen [40], and visualized with Matplotlib, is shown in Figure 2. The fractional coordinates of the high-symmetry points with respect to the reciprocal-lattice vectors are Γ (0.000, 0.000, 0.000), $Y_2$ (0.500, 0.500, 0.000), E (0.509, 0.509, 0.491), $M_2$ (0.500, 0.500, 0.500), D (0.649, 0.351, 0.500), $D_2$ (0.351, −0.351, 0.500), A (0.000, 0.000, 0.500), $E_2$ (0.491, 0.491, 0.509), $C_2$ (0.646, 0.354, 0.000), C (0.354, −0.354, 0.000), $V_2$ (0.500, 0.000, 0.000), and $L_2$ (0.500, 0.000, 0.500). The high-symmetry path used for phonon and electronic band structure calculations is Γ–$Y_2$–E | $M_2$–D | $D_2$–A–$E_2$ | $Y_2$–$C_2$ | C–Γ–$V_2$ | $L_2$–Γ, in which the vertical bars denote discontinuities between individual path segments.

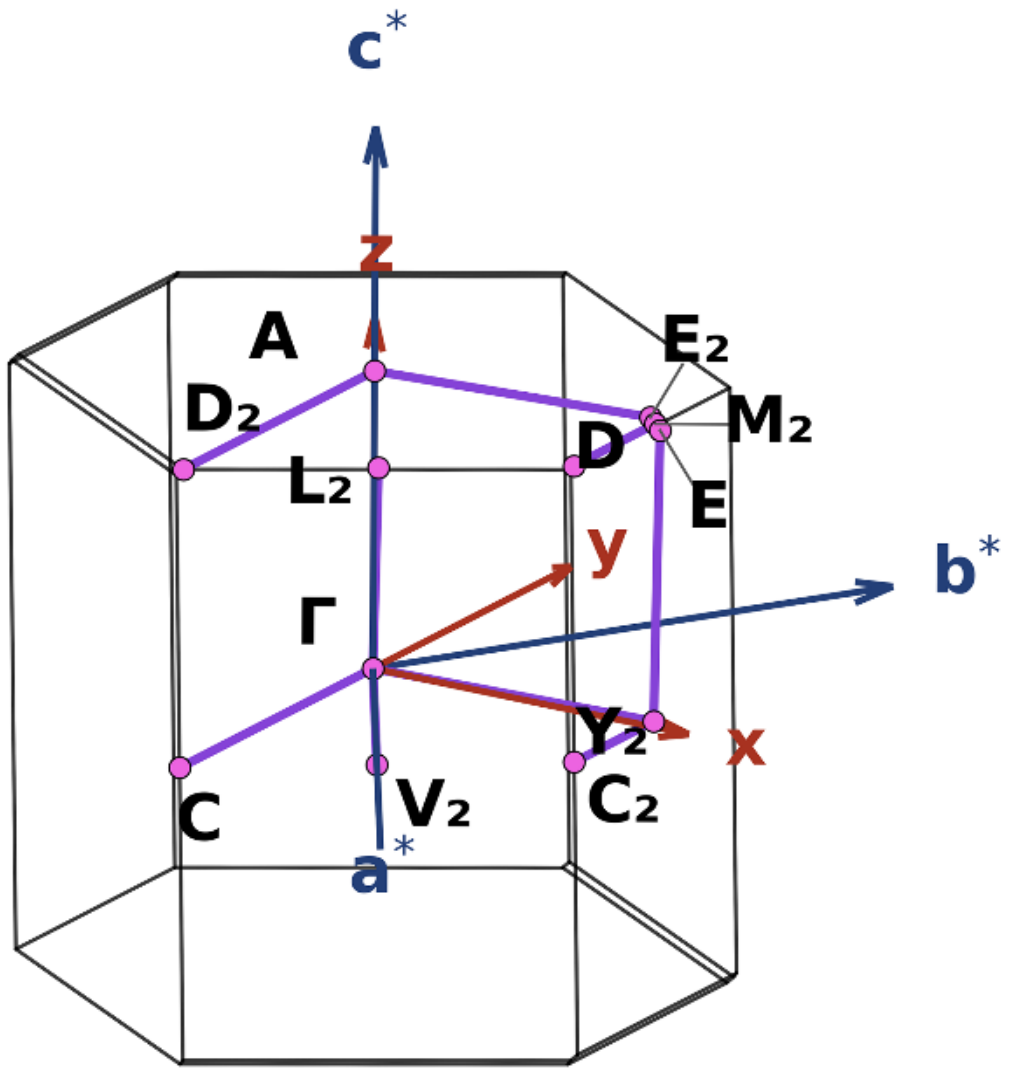

**Figure 2.** First Brillouin zone of monoclinic LiPNOF with labeled high-symmetry points and the k-point path used for the electronic band-structure calculation. The Cartesian axes are shown in red, the reciprocal-lattice vectors in dark blue, and the selected high-symmetry path in purple.

The dynamical stability of LiPNOF was then verified by calculating the phonon frequencies in the first Brillouin zone using DFPT. The phonon band structure along the high-symmetry path $\Gamma$–$Y_2$–E | $M_2$–D | $D_2$–A–$E_2$ | $Y_2$–$C_2$ | C–$\Gamma$–$V_2$ | $L_2$–$\Gamma$ is shown in Figure 3. No significant imaginary phonon modes are observed, indicating the dynamical stability of the predicted phase. Minor negative frequencies of approximately $-2\ \text{cm}^{-1}$ near $\Gamma$ are attributed to numerical inaccuracies.

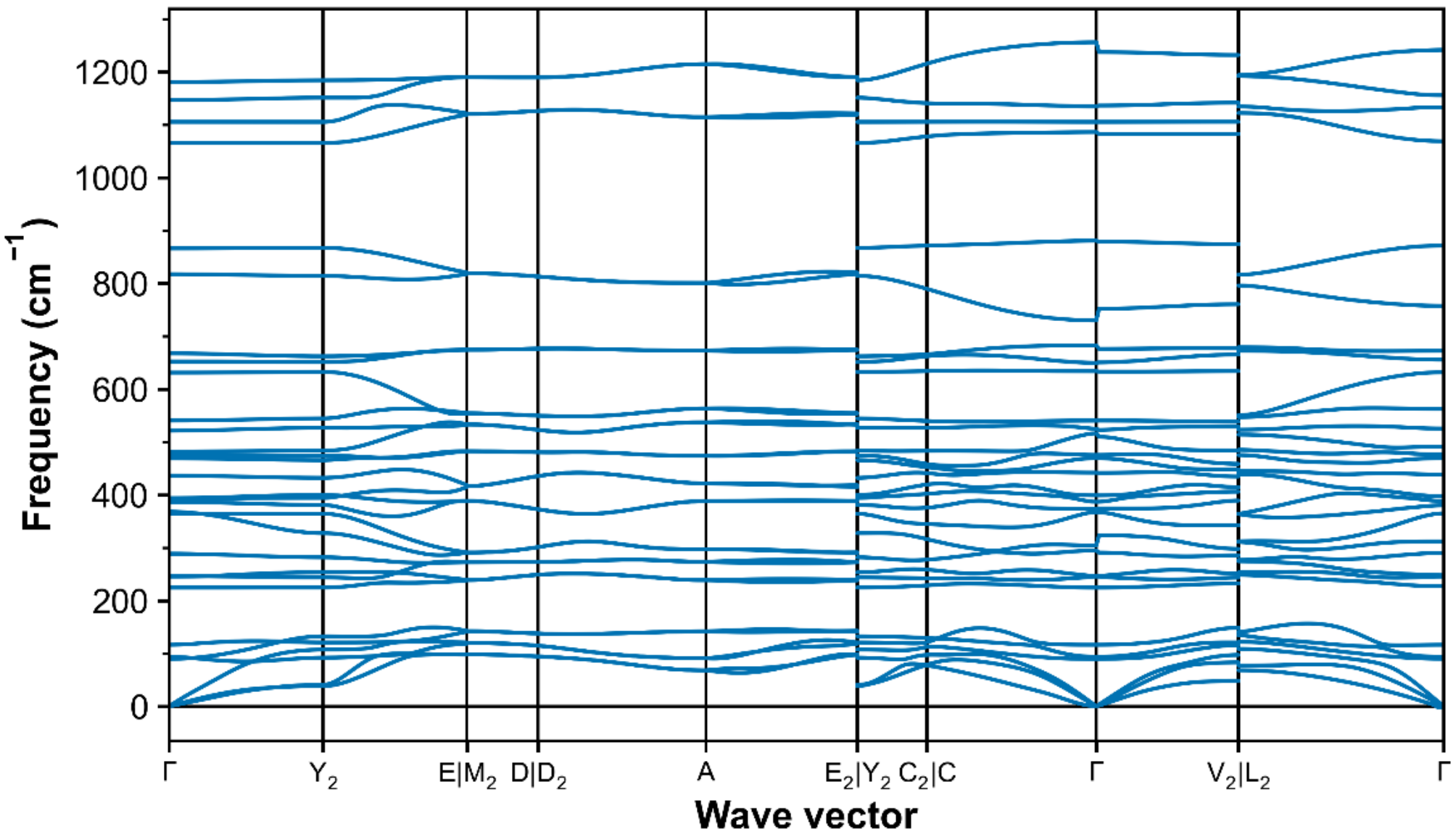

**Figure 3.** Phonon band structure of LiPNOF calculated within DFPT along the high-symmetry path $\Gamma$–$Y_2$–E | $M_2$–D | $D_2$–A–$E_2$ | $Y_2$–$C_2$ | C–$\Gamma$–$V_2$ | $L_2$–$\Gamma$.

Finally, the thermodynamic stability of the predicted structure was assessed. A convex hull was constructed from the lowest-energy LiPNOF polymorphs together with the competing phases of the Li–P–N–O–F chemical space. The predicted LiPNOF structure lies directly on the convex hull (Ehull = 0), indicating thermodynamic stability.

## B. Electronic structure

The HSE06 calculations yield an indirect fundamental band gap of 7.0 eV (Figure 4), with the valence-band maximum at $k = (1/3, 1/3, 0)$ and the conduction-band minimum at $\Gamma$. The valence band is almost dispersionless near its maximum, and the minimum direct gap at $\Gamma$ is therefore only slightly larger than the indirect one. Both values exceed the 6.3 eV criterion commonly adopted for promising deep-ultraviolet NLO materials [1]. Because the onset of strong optical absorption is determined by direct transitions, the cutoff wavelength was estimated from the direct gap as $\lambda_{\text{cutoff}} \approx 1240/E_{\text{g}}$, which gives approximately 177 nm; the indirect gap yields essentially the same estimate. This value indicates the potential transparency of LiPNOF in the deep-ultraviolet region, but it should not be identified directly with the measured absorption edge, which may also be affected by excitonic effects and defect-related states.

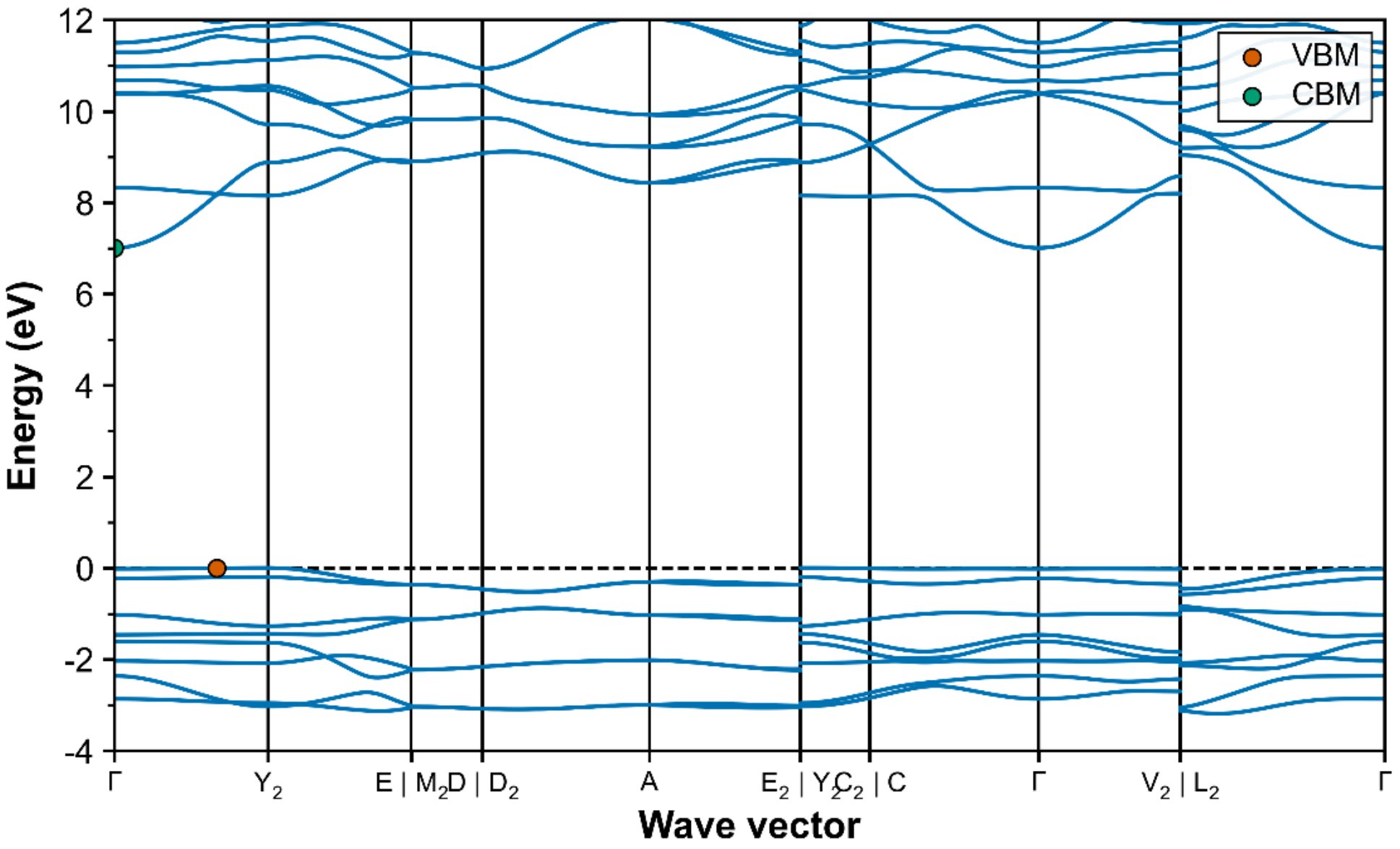

**Figure 4.** HSE06 electronic band structure of LiPNOF along the high-symmetry path $\Gamma–Y_2–E$ | $M_2–D$ | $D_2–A–E_2$ | $Y_2–C_2$ | $C–\Gamma–V_2$ | $L_2–\Gamma$. The valence-band maximum and the conduction-band minimum are marked by orange and green circles, respectively. The energy zero is set at the valence-band maximum.

The total density of states and orbital-resolved partial density of states are shown in Figure 5. Because of the projection scheme implemented in VASP, the projected densities of states do not sum to the total density of states. Within the considered valence-band energy range down to −10 eV, the electronic states are predominantly composed of N-2*p*, O-2*p*, and F-2*p* states, with P-3*p* contributions occurring within the same energy regions. The overlapping features of the P-3*p* and anion 2*p* states indicate substantial *p–p* orbital mixing associated with the P–N, P–O, and P–F bonds. The upper valence bands are dominated by N-2*p* and O-2*p* states, whereas the F-2*p* states are mainly distributed at lower energies. The bottom of the conduction band is primarily composed of P-3*p* states, with smaller contributions from the anion *p* states and Li-2*p* states. Thus, the band-edge electronic states are mainly represented by occupied N-$2p$ and O-$2p$ states at the valence-band edge and unoccupied P-$3p$ states at the conduction-band edge. These results indicate the important contribution of the P-centered $PN_2OF$ tetrahedra to the electronic structure of LiPNOF near the band edges.

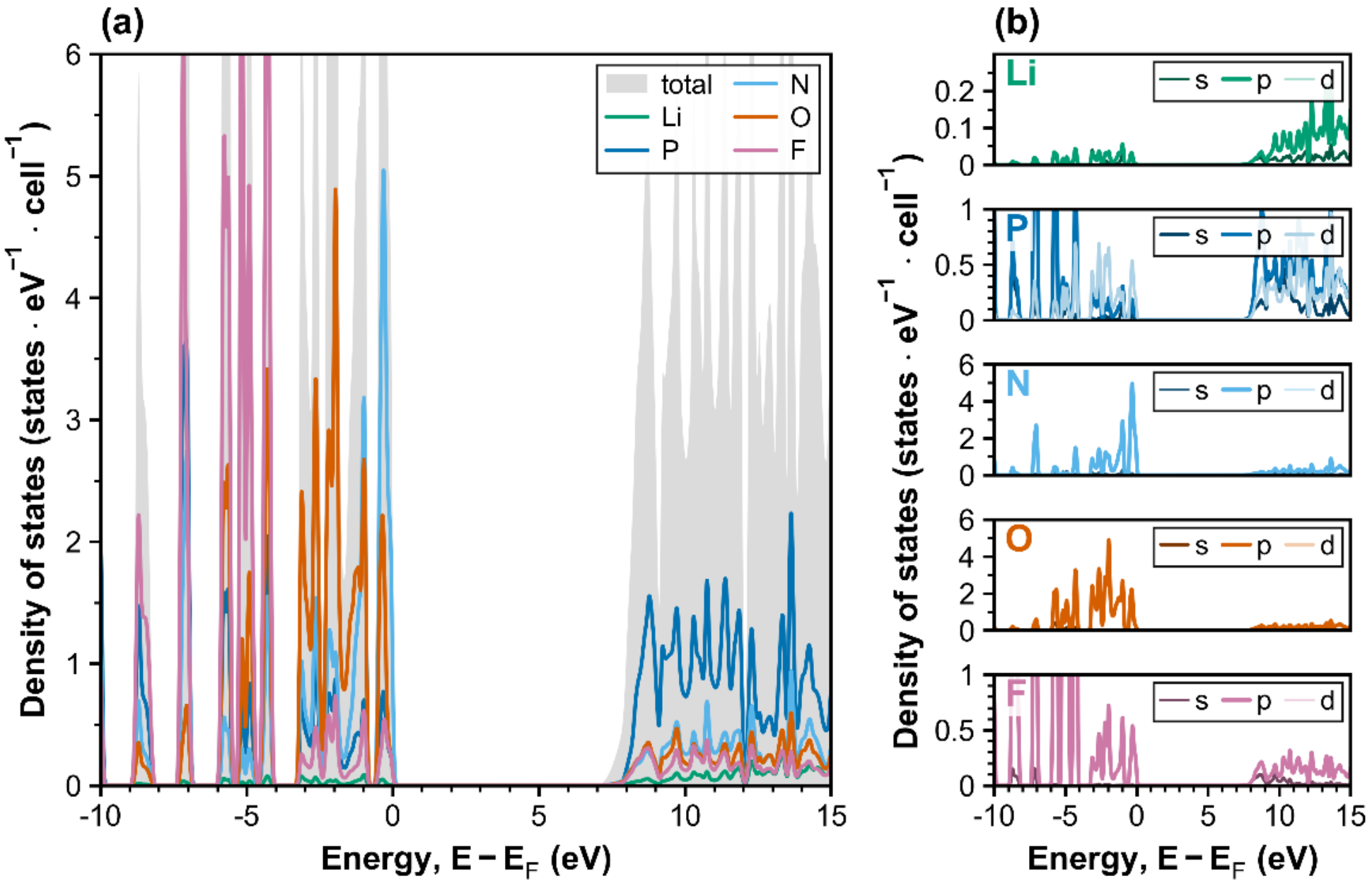

**Figure 5.** Total and projected densities of states of LiPNOF calculated with the HSE06 functional: (a) element-resolved DOS and (b) orbital-resolved PDOS. The Fermi level is set to 0 eV.

## C. Linear and nonlinear optical properties

The optical anisotropy of LiPNOF was evaluated at the HSE06 level using the principal refractive indices obtained by diagonalizing the real part of the dielectric tensor. In the static limit, the principal indices are $n_p = 1.451$, $n_m = 1.524$, and $n_g = 1.554$, ordered as $n_p < n_m < n_g$. At the reference wavelength of 1064 nm, the maximum principal birefringence is $\Delta n = 0.105$. This value is more than twice the commonly used screening criterion of $\Delta n \geq 0.05$ for UV/DUV NLO materials [4], indicating pronounced optical anisotropy in LiPNOF. The calculated refractive-index dispersion further indicates that phase matching is possible at a fundamental wavelength of 378.9 nm, corresponding to second-harmonic generation at 189.5 nm in the DUV region.

The second-order nonlinear optical response of LiPNOF was evaluated using two complementary approaches: the perturbation-expansion-after-discretization method within DFPT and the independent-particle approximation. The PEAD calculation was used to obtain the static SHG tensor $d(0)$, whereas the IPA approach was employed to evaluate the SHG response $d(-2\omega;\omega,\omega)$ in the low-frequency limit.

Because the IPA calculation was based on the LDA electronic structure, a scissor correction of 1.8 eV, equal to the difference between the HSE06 and LDA band gaps of LiPNOF (7.0 and 5.2 eV), was applied to compensate for the underestimated gap and to provide a more reliable description of interband optical transitions.

For comparison with the PEAD result, the low-frequency limit of the IPA response was considered. The lowest photon energy of the calculated energy grid, 0.0816 eV, corresponds to the long-wavelength region and can be regarded as an approximation to the static limit. The resulting $d$ tensors are expressed in the Cartesian coordinate system shown in Figure 1 and are given below in Voigt notation, in units of pm $V^{-1}$.

$$d_{LiPNOF}\,(PEAD) = \begin{bmatrix} 0.93 & -0.29 & -0.38 & 0.00 & 0.22 & 0.00 \\ 0.00 & 0.00 & 0.00 & 0.80 & 0.00 & -0.29 \\ 0.22 & 0.80 & \mathbf{-1.66} & 0.00 & -0.38 & 0.00 \end{bmatrix}$$

$$d_{LiPNOF}\,(IPA) = \begin{bmatrix} 0.36 & -0.78 & -0.67 & 0.00 & 0.19 & 0.00 \\ 0.00 & 0.00 & 0.00 & 0.85 & 0.00 & -0.59 \\ 0.08 & 0.70 & \mathbf{-1.61} & 0.00 & -0.48 & 0.00 \end{bmatrix}$$

In both approaches the dominant tensor component is $d_{33}$. The PEAD calculation gives $|d_{33}| = 1.66$ pm $V^{-1}$, and the low-frequency IPA result gives $|d_{33}| = 1.61$ pm $V^{-1}$. The differences in individual tensor components reflect the different physical formulations of the two schemes: a perturbed-total-energy expansion in PEAD and a sum over interband electronic transitions in IPA.

To provide an orientation-averaged measure of the SHG response, the Kurtz–Perry coefficient $d_{KP}$ was also evaluated from the full $d$ tensor using the standard rotational-averaging expression [55]. The resulting values are $d_{KP} = 0.91$ pm $V^{-1}$ for PEAD and 0.98 pm $V^{-1}$ for the low-frequency IPA response. The close agreement between these values indicates that, despite differences in the individual tensor components, both approaches predict a similar overall magnitude of the orientation-averaged SHG response, on the order of 1 pm $V^{-1}$.

To assess the relative magnitude of the nonlinear response, the SHG tensor of the benchmark crystal $KH_2PO_4$ was calculated within the same IPA scheme, using a scissor correction of 1.9 eV taken as the difference between the HSE06 and LDA band gaps of KDP (7.5 and 5.6 eV, respectively). The resulting value, $d_{36} = 0.53$ pm $V^{-1}$, is in reasonable agreement with the experimental value of $d_{36} = 0.39$ pm $V^{-1}$ [2]. An overestimation of this magnitude relative to the experimental value is commonly observed in first-principles calculations of SHG coefficients [17]. The largest SHG coefficient of LiPNOF, $|d_{33}| = 1.61$ pm $V^{-1}$, is therefore about three times larger than the calculated value for KDP, indicating a pronounced SHG response for a wide-band-gap non-π-conjugated material.

## D. Comparison with other DUV NLO materials

Taken together, the results above show that *Cc*-LiPNOF combines the key characteristics required of a promising deep-ultraviolet nonlinear optical material. It possesses a wide band gap of $E_g = 7.0$ eV, while its largest nonzero second-harmonic generation coefficient reaches $|d_{33}| = 1.61–1.66$ pm/V, approximately three times that of KDP calculated using the same computational scheme. The birefringence of LiPNOF is $\Delta n = 0.105$ at 1064 nm.

To compare LiPNOF with a broad range of known and theoretically predicted nonlinear optical materials, the open-access SHG-25 dataset was employed [17]. The dataset contains approximately 2200 noncentrosymmetric inorganic semiconductors, for which the static second-harmonic generation tensors were calculated using density-functional perturbation theory as implemented in ABINIT at the LDA level [55]. To place LiPNOF on the same footing as this dataset, both LiPNOF and the benchmark KDP crystal were recomputed following the SHG-25 protocol, in which the second-harmonic generation coefficients and the birefringence are evaluated in the static limit from DFPT in ABINIT at the LDA level, without a scissor correction, whereas the band gap is obtained with the HSE06 functional in VASP. The consistency of this scheme with the SHG-25 data was verified for the benchmark KDP crystal across all three quantities used in the comparison: the present calculations give a static PEAD SHG coefficient of 0.57 pm/V, a birefringence of 0.055, and a band gap of 7.5 eV, in close agreement with the corresponding SHG-25 values of 0.59 pm/V, 0.048, and 7.3 eV [17]. This agreement indicates that differences in the computational settings have only a minor effect and supports a direct comparison of LiPNOF with the materials in the dataset. Evaluated within the same scheme, LiPNOF has a static second-harmonic generation coefficient of $|d_{33}| = 1.66$ pm/V, a birefringence of $\Delta n = 0.194$, and a band gap of 7.0 eV; these dataset-consistent values are used only for this comparison and differ from the HSE06 results reported above, in particular the birefringence $\Delta n = 0.105$ at 1064 nm.

Based on these data, a three-dimensional Pareto analysis was performed (Figure 6), treating the band-gap-derived short-wavelength cutoff edge $\lambda_{cutoff}$, the birefringence $\Delta n$, and the static SHG coefficient ($|d_{max}|$) as the three optimization criteria. For this comparison we retained the compounds that are either thermodynamically stable, with an energy above the convex hull below 0.01 eV/atom, or experimentally observed, i.e. reported in the ICSD (flagged as non-theoretical in the Materials Project [32]). When all three properties are considered simultaneously, LiPNOF lies on the Pareto front: no other compound in the selected dataset performs at least as well in all three criteria and strictly better in at least one. LiPNOF is therefore Pareto-optimal in this three-property space, combining a short cutoff edge with pronounced birefringence and a substantial SHG coefficient.

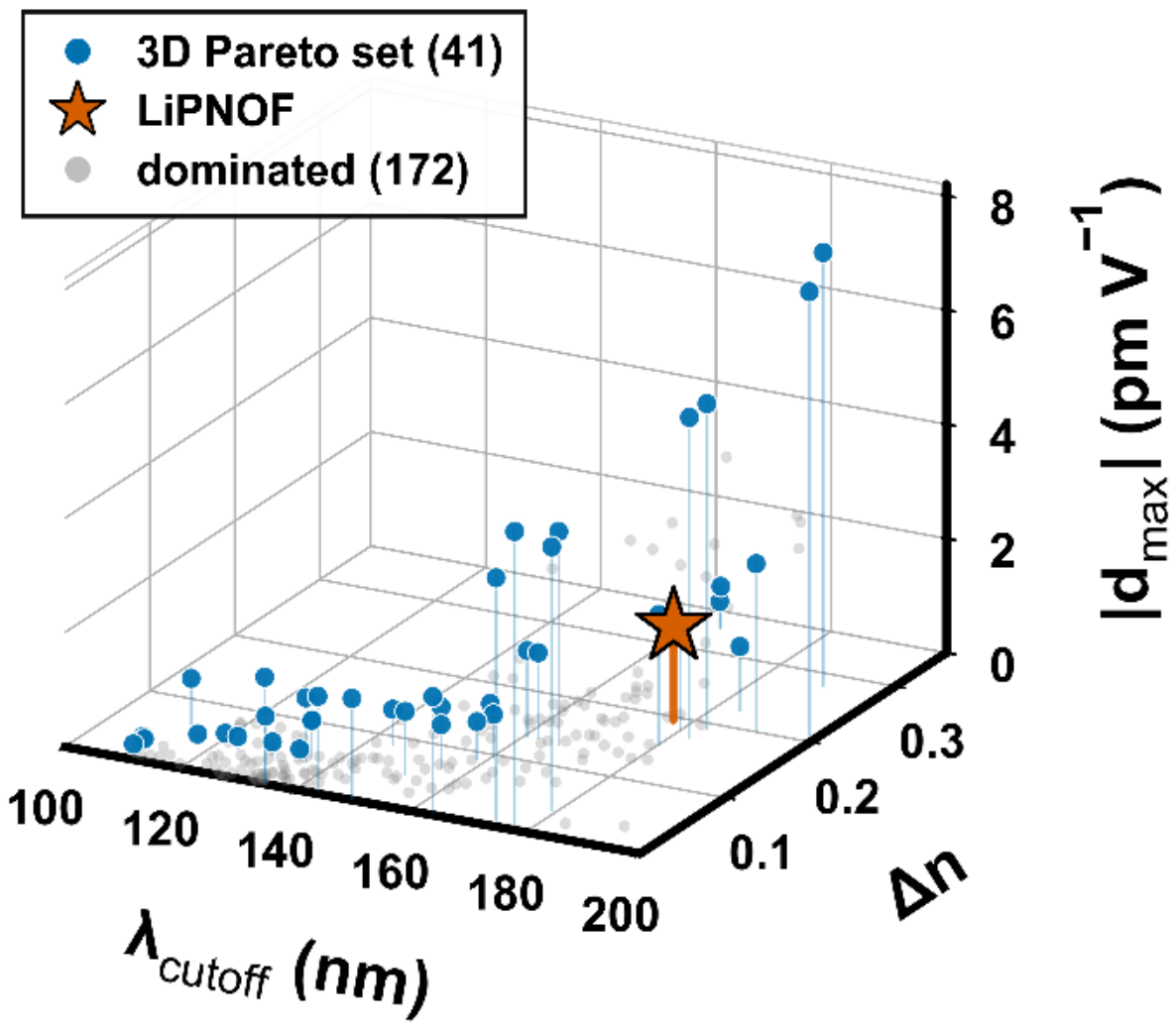

**Figure 6.** Position of LiPNOF on the three-dimensional Pareto front for nonlinear optical materials, defined by the band-gap-derived short-wavelength cutoff edge $\lambda_{cutoff}$, the birefringence $\Delta n$, and the static second-harmonic generation coefficient. Blue markers denote the Pareto-optimal compounds that form the front and gray markers the dominated compounds; LiPNOF is marked by an orange star. Vertical stems connect the Pareto-optimal points to the $\lambda_{cutoff}$–$\Delta n$ base plane.

## E. Suggestions for synthesis

Beyond thermodynamic and dynamical stability, the synthesizability of LiPNOF was further assessed using data-driven models trained on experimentally reported inorganic compounds. The composition-based Synthesizability-stoi-CGNF [51] model assigned LiPNOF a score of 0.908, averaged over an ensemble of 100 models. This value exceeds the model decision threshold of 0.741 and therefore classifies the LiPNOF stoichiometry as synthesizable according to the composition-based model.

To identify candidate precursors, we additionally employed the SynthesisSimilarity model [52], which recommends precursor sets by identifying experimentally synthesized materials with similar synthesis-informed representations and transferring their precursor choices to the target composition. The suggested precursor sets were treated as initial chemical hypotheses and were subsequently subjected to thermodynamic filtering. Among the stoichiometrically direct routes, the following reaction is of particular interest:

$$5\ \mathrm{LiF} + \mathrm{P_3N_5} + \mathrm{P_2O_5} \rightarrow 5\ \mathrm{LiPNOF}$$

Using consistently calculated 0 K DFT energies for all phases, the reaction energy was found to be -0.053 eV/atom. In addition, LiPNOF is lower in energy than the lowest-energy competing phase assemblage at the same overall composition by approximately 0.008 eV/atom. Thus, within the employed 0 K DFT framework, the proposed reaction exhibits a modest energetic preference toward LiPNOF, although this small energy separation lies within the typical uncertainty of DFT energetics.

The chemical plausibility of this route is supported by reported syntheses of related P–N–O and P–O–F compounds. $P_3N_5$ is widely used as a structural nitrogen source in nitridophosphates and reacts experimentally with $Li_2O$ or $Li_3N$ to form crystalline Li–P–O–N phases [56–58], whereas LiF is a common fluorine source in the preparation of lithium fluorophosphates [59–61]. Thus, the relevant P–N–O and P–O–F chemical transformations have independent experimental precedents.

A particularly close precedent exists for the two-step incorporation of nitrogen and fluorine into a lithium phosphate system [24], where a Li–P–O glass was first nitrided at 700 °C to obtain an oxynitride, LiPO(N), and subsequently remelted with LiF under an $N_2$ flow, yielding oxyfluoronitride phosphate glasses. Chemical analysis and solid-state NMR spectroscopy showed that fluorine is not confined to a residual LiF phase but is also bonded to the phosphate network, and the authors further discussed the formation of local $PO_2FN$ units. This provides experimental evidence that nitrogen and fluorine can be incorporated simultaneously into a single Li–P–O network and that fluorine can be introduced through LiF into a pre-nitrided system.

It should be emphasized that this literature example concerns amorphous materials and involves a melting step, and therefore does not constitute direct proof that crystalline LiPNOF can be obtained. It does, however, confirm the chemical compatibility of the Li–P–N–O–F system. Taken together, these results support the chemical plausibility of LiPNOF formation and motivate experimental investigation, while they do not establish a specific synthesis protocol or guarantee formation of the predicted crystalline polymorph.

# IV. CONCLUSIONS

Evolutionary crystal structure prediction combined with first-principles calculations identifies LiPNOF as a thermodynamically stable phase of the Li–P–N–O–F system: it lies on the convex hull and shows no significant imaginary phonon modes. The compound crystallizes in the noncentrosymmetric monoclinic space group *Cc* (No. 9) and forms a three-dimensional framework of anion-sharing $PN_2OF$ and $LiO_2FN$ tetrahedra. HSE06 calculations give an indirect band gap of 7.0 eV, corresponding to a band-gap-derived cutoff wavelength of about 177 nm. The largest SHG coefficient, $|d_{33}|$ = 1.61–1.66 pm V−1, is about three times the value obtained for KDP within the same computational scheme, and the maximum birefringence is $\Delta n$ = 0.105 at 1064 nm. The calculated refractive-index dispersion further indicates that phase matching is possible at a fundamental wavelength of 378.9 nm, corresponding to second-harmonic generation at 189.5 nm in the DUV region.

Relative to the SHG-25 dataset, and evaluated on a consistent computational footing, LiPNOF lies on the three-dimensional Pareto front defined by the band-gap-derived cutoff edge, the birefringence, and the static SHG coefficient, since no other compound in the selected dataset performs at least as well in all three criteria and strictly better in at least one. These predictions await experimental verification, but they suggest that phosphorus-centered P–N–O–F units may serve as functional building blocks for Be-free non-π-conjugated DUV NLO materials.

# ACKNOWLEDGEMENTS

The work was funded by Russian Science Foundation grant № 24-43-00162. The calculations were performed on Oleg supercomputer at Skoltech and the heterogeneous computing platform HybriLIT (LIT, JINR).